\documentclass[11pt]{article}
\usepackage[utf8]{inputenc}
\usepackage[T1]{fontenc}
\usepackage{times}
\usepackage{geometry}
\usepackage{graphicx,booktabs,tabularx,amsmath,amssymb,float}
\usepackage[font=small,labelfont=bf]{caption}
\usepackage[hidelinks]{hyperref}
\title{Behavior-Aware Explainable AI for IoMT Intrusion Detection Under Cross-Attack-Family and Cross-Dataset Shift}
\author{
Sumit Barua\\
Department of Computer Science, Western Michigan University\\
Kalamazoo, MI, USA\\
\texttt{sumit.barua@wmich.edu}
}
\date{}

\begin{document}

\maketitle

\begin{abstract}
The reported effectiveness of Internet of Medical Things (IoMT) intrusion detectors can depend substantially on the composition of unseen attack families. We investigated this dependence using the WiFi/MQTT partitions of CICIoMT2024 (7,160,831 training and 1,614,182 test records before sampling). On a balanced internal test set of 75,214 records, XGBoost achieved an F1-score of 0.9993. Reducing the input from 45 to 20 features yielded an F1-score of 0.9992 and retained eight of the ten highest-ranked features by mean absolute SHAP value. A separate detector trained on benign traffic and two denial-of-service families detected 17,910 of 27,676 reconnaissance records but missed all 1,744 ARP spoofing and 1,747 malformed MQTT records. Pooled recall was 57.46\%, compared with 21.57\% when each unseen family received equal weight. In an exploratory transfer test using ten approximately matched features, a CICIoMT2024 model flagged 14,271 of 14,272 benign records in WUSTL-EHMS ($n=16{,}318$). These results illustrate why evaluation should report family-specific detection and false alarms alongside aggregate scores and document how each dataset measures traffic.
\end{abstract}

\vspace{0.5cm}

\section{Introduction}
\subsection{Background and Motivation}
The Internet of Medical Things (IoMT) is reshaping healthcare by enabling continuous patient monitoring, remote diagnostics, connected medical devices, and data-driven clinical workflows \cite{SiAhmed2023, Lipsa2025, Kok2023}. However, the same connectivity that improves healthcare delivery also expands the cyberattack surface. IoMT environments integrate heterogeneous sensors, wireless communication protocols, embedded devices, gateways, and cloud-connected services, making them attractive targets for adversaries seeking to disrupt clinical operations or compromise sensitive medical data \cite{Khan2022, Zhang2024, Alsharaiah2025}.

Machine Learning (ML) and Deep Learning (DL)-based network intrusion detection systems have therefore become important tools for identifying malicious IoMT traffic, especially as conventional signature-based mechanisms struggle against evolving attacks and resource-constrained medical networks \cite{Ullah2021, Ravi2023, Salehpour2025}. However, high internal detection accuracy alone is not sufficient for trustworthy deployment. Many high-performing models operate as black boxes, making it difficult to determine which network-flow behaviors drive alerts \cite{Zhang2022, AbouElHouda2022}. Moreover, models evaluated only on static in-domain splits may fail under unseen attack families or independent external datasets \cite{Moustafa2023, Gyamfi2022}.

For a binary detector, two test sets with equal numbers of attacks and benign records can give very different estimates of attack recall. If a detector recognizes one common family but misses two others, the proportion of records from the common family largely determines pooled recall. This study examines that dependence alongside the sensitivity of model explanations to feature selection and the limits of transferring network measurements across testbeds.

\subsection{Related Work}
A substantial body of research has investigated intelligent anomaly and intrusion detection for IoT and IoMT networks \cite{SiAhmed2023, Ullah2021, Mothukuri2022}. Deep learning approaches have been used to capture complex traffic patterns in IoT and medical-network environments \cite{Ullah2021, Ravi2023}, while optimized and lightweight frameworks have been proposed to support resource-constrained IoMT settings \cite{Salehpour2025, AlHawawreh2021}. In parallel, tree-based ensemble methods such as Random Forest \cite{Breiman2001} and eXtreme Gradient Boosting (XGBoost) \cite{Chen2016} remain widely used for tabular network-flow intrusion detection because they can capture nonlinear feature interactions and often perform competitively on structured security datasets \cite{Zhang2024}. However, many of these studies primarily emphasize detection performance within a single dataset.

Explainable Artificial Intelligence (XAI) has increasingly been adopted to improve trust in cybersecurity and IoT intrusion-detection models \cite{Kok2023, Zhang2022}. SHapley Additive exPlanations (SHAP) \cite{Lundberg2017} are commonly used to quantify feature-level contributions in general IoT security systems \cite{AbouElHouda2022, BinHulayyil2025} and IoMT-specific intrusion detection \cite{Khan2022, Hosain2025}. Recent studies have applied explainability to spoofing detection, transformer-based IoMT security, and interpretable dimensionality reduction \cite{Lipsa2025, Alsharaiah2025}. Nevertheless, most XAI-based IDS studies report individual feature rankings, while fewer studies translate those explanations into broader network-flow behavior groups that are easier for security analysts to interpret.

Public benchmark datasets have also shaped IoT and IoMT intrusion-detection research. Earlier healthcare-security studies used controlled or simulated environments such as WUSTL-EHMS-2020 \cite{Shaikh2024, hady2020intrusion}, while newer datasets such as Edge-IIoTset \cite{Ferrag2022} and CICIoMT2024 \cite{DadkhahIoMT2024} provide diverse multi-protocol attack scenarios. Work on standardized feature definitions has further emphasized the need for more consistent NIDS dataset evaluation \cite{Sarhan2022}. However, feature compatibility alone does not guarantee cross-dataset generalization, because traffic distributions, device settings, and attack implementations can differ substantially across datasets.

Recent work has examined both unseen attacks and cross-dataset transfer. Sharma and Sharma held out attack categories in turn to evaluate open-set detection in a federated setting \cite{SharmaFedHEAL2026}. Alajaji evaluated transfer between CICIoMT2024 and WUSTL-EHMS, among other datasets, and studied how locally labeled examples affect performance \cite{AlajajiShift2026}.

\subsection{Literature Gaps}
Three questions about the interpretation of IoMT intrusion-detection results motivate this study.

\begin{enumerate}
    \item \textbf{How feature reduction changes the explanation.}
    Feature-level explanations can identify influential inputs in IoMT detectors \cite{Hosain2025,Lipsa2025}. Yet two models can share their highest-ranked features while assigning different shares of their total attribution to packet size, timing, or other traffic characteristics. Comparing both levels of explanation helps identify changes that a list of shared features can miss.

    \item \textbf{How the mix of unseen attacks affects recall.}
    Holding out one attack category at a time measures performance on each excluded category \cite{SharmaFedHEAL2026}. When several families are absent from training and appear together at test time, their relative frequencies determine how much each contributes to pooled recall. Comparing pooled and equally weighted recall on the same predictions isolates the effect of that weighting.

    \item \textbf{What a cross-dataset test measures.}
    Standardized feature definitions support comparisons across intrusion-detection datasets \cite{Sarhan2022}. When only approximate matches are available, a transfer error can reflect differences in how traffic was measured as well as differences in the traffic itself. Documenting the mapping and comparing transferred and locally trained models helps establish what the available measurements support in each testbed.
\end{enumerate}

\subsection{Research Questions}
This study addresses six questions.

\begin{enumerate}
    \item How effectively do linear and ensemble machine-learning models detect benign and malicious traffic under a controlled, balanced CICIoMT2024 evaluation setting?

    \item To what extent can reduced XGBoost feature subsets preserve the predictive performance of the full 45-feature model?

    \item Which individual network-flow features and behavior-level feature groups contribute most strongly to IoMT intrusion-detection decisions?

    \item How much do the ten highest-ranked features by mean absolute SHAP value overlap between the full and Top-20 XGBoost models?

    \item How does detection vary across three attack families excluded from training, and how does their relative frequency affect pooled recall?

    \item How does an XGBoost model perform on WUSTL-EHMS under an approximate ten-feature mapping, and how do the two in-domain models rank these inputs?
\end{enumerate}

\subsection{Contributions}
\begin{itemize}
    \item We quantify how attack-family prevalence affects pooled recall by comparing the same detector under the observed family mix, equal weighting of family recalls, and balanced subsampling.
    \item We compare the number of missed attacks, the overlap of leading SHAP features, and the distribution of absolute attribution across five traffic-feature groups as the input set is reduced from 45 to 20 features.
    \item We distinguish errors made by a transferred detector from the performance of models fitted locally on WUSTL-EHMS. We identify mismatches in the underlying measurements that limit interpretation of the transfer results.
\end{itemize}

\section{Materials and Methods}
\label{sec:methods}
\begin{figure}[H]
    \centering
    \includegraphics[width=\linewidth]{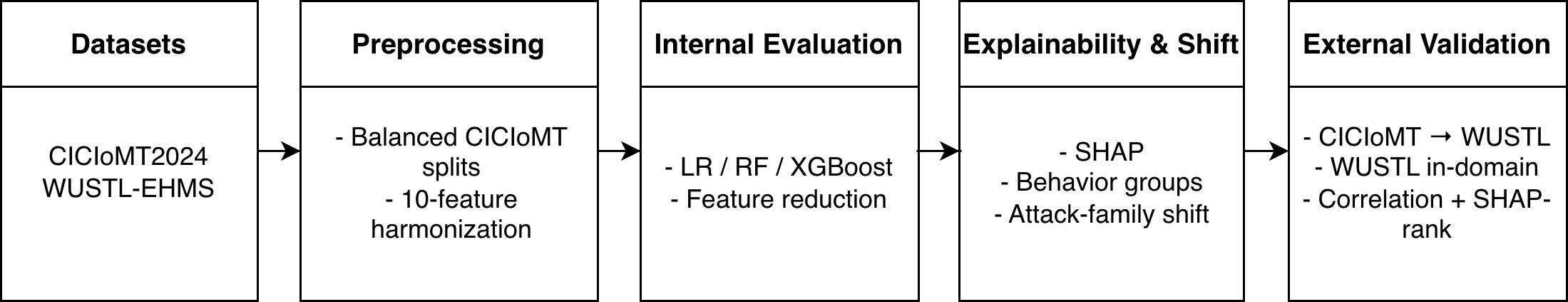}
    \caption{Study workflow. The internal models used a mixture of attack families. Training for a separate model excluded three attack families. Cross-dataset testing used a ten-feature mapping.}
    \label{fig:workflow}
\end{figure}

Figure~\ref{fig:workflow} summarizes the internal comparison, the held-out attack-family experiment, and the exploratory cross-dataset test. The models for the three experiments were fitted separately.

\subsection{Dataset Selection}
Two publicly available healthcare-network security datasets were used. CICIoMT2024~\cite{DadkhahIoMT2024} was selected as the primary dataset because it contains recent Internet of Medical Things (IoMT) traffic generated from WiFi- and MQTT-enabled medical devices and includes multiple benign and attack traffic scenarios. The WiFi/MQTT attack subset was used because it provides extracted tabular network-flow features suitable for reproducible machine-learning experiments without requiring raw packet-level feature extraction. After adding three metadata and label fields, the combined CICIoMT2024 training partition contained 7,160,831 samples and 48 columns, while the original combined testing partition contained 1,614,182 samples and 48 columns.

WUSTL-EHMS-2020~\cite{hady2020intrusion} provides a separate healthcare monitoring testbed. The analyzed file contained 16,318 records with 45 columns, including network and physiological measurements. The binary labels identified 14,272 normal records and 2,046 attacks (1,124 spoofing and 922 data alteration). The different measurement schema makes this dataset useful for examining the limitations of direct transfer.

\subsection{CICIoMT2024 Feature Set and Target Definition}
Each CICIoMT2024 record contained 45 predictive network-flow features and three non-feature columns: \texttt{source\_file}, \texttt{attack\_type}, and \texttt{binary\_label}. The target variable was \texttt{binary\_label}, where benign traffic was encoded as 0 and attack traffic as 1. The \texttt{source\_file} and \texttt{attack\_type} columns were retained only for auditing, attack-family grouping, and shift analysis and were excluded from model training to avoid leakage.

The predictive features included timing/rate attributes, protocol indicators, packet-size statistics, TCP flag/count variables, and statistical flow descriptors. Examples include \texttt{Duration}, \texttt{Rate}, \texttt{Srate}, \texttt{Drate}, \texttt{IAT}, \texttt{Tot size}, \texttt{AVG}, \texttt{Min}, \texttt{Max}, \texttt{TCP}, \texttt{UDP}, \texttt{ARP}, \texttt{syn\_count}, \texttt{rst\_count}, \texttt{Magnitue}, \texttt{Variance}, and \texttt{Weight}. The spelling of \texttt{Magnitue} was preserved as provided in the dataset.

\subsection{Data Cleaning and Internal Balanced Splits}
Before modeling, the internal splits were checked for shape consistency, column consistency, missing values, infinite values, duplicate rows, and numeric feature types. The original CICIoMT2024 training data were highly imbalanced, containing 192,732 benign samples and 6,968,099 attack samples. The original testing data contained 37,607 benign samples and 1,576,575 attack samples. Balanced subsets gave benign and attack records equal weight in internal evaluation. Precision and F1 therefore describe this sampled class mix. From the original training partition, 190,000 benign and 190,000 attack samples were randomly selected using a fixed random seed of 42. These were divided into 150,000 benign and 150,000 attack samples for training, and 40,000 benign and 40,000 attack samples for validation. For the internal test set, all 37,607 benign samples from the original test partition were retained, and an equal number of attack samples was randomly selected from the original test attack pool. The resulting balanced internal datasets are summarized in Table~\ref{tab:internal_splits}. The original train/test separation was preserved throughout the internal evaluation. Validation samples were drawn only from the original training partition, and the final internal test set was drawn only from the original testing partition.

\begin{table}[H]
\centering
\caption{Balanced CICIoMT2024 internal evaluation splits.}
\label{tab:internal_splits}
\begin{tabular}{lrrrr}
\hline
\textbf{Split} & \textbf{Samples} & \textbf{Benign} & \textbf{Attack} & \textbf{Columns} \\
\hline
Training & 300,000 & 150,000 & 150,000 & 48 \\
Validation & 80,000 & 40,000 & 40,000 & 48 \\
Testing & 75,214 & 37,607 & 37,607 & 48 \\
\hline
\end{tabular}
\end{table}

\subsection{Baseline Model Selection}
\label{subsec:model_selection}

Three machine-learning models were evaluated: Logistic Regression, Random Forest, and XGBoost. Logistic Regression was selected as a simple linear baseline to determine whether the benign and attack classes could be separated using a linear decision boundary. Since Logistic Regression is sensitive to feature scale, \texttt{StandardScaler} was fitted only on the training data and then applied to validation and test data.

Random Forest was selected as a nonlinear ensemble baseline because it can model feature interactions, is robust to noisy tabular features, and is commonly used for intrusion-detection benchmarks. XGBoost was selected as the main gradient-boosting model because it performs well on structured tabular data, captures nonlinear interactions, and supports both built-in feature importance and SHAP-based explanation. Since the processed internal training data were balanced, no class weighting was applied in the primary CICIoMT2024 experiments.

The model configurations are shown in Table~\ref{tab:hyperparameters}.

\begin{table}[H]
\centering
\caption{Model configurations used in the internal experiments.}
\label{tab:hyperparameters}
\small\begin{tabularx}{\linewidth}{@{}l>{\raggedright\arraybackslash}X@{}}
\hline
\textbf{Model} & \textbf{Configuration} \\
\hline
Logistic Regression & \texttt{max\_iter=1000}, \texttt{random\_state=42}, \texttt{n\_jobs=-1} \\
Random Forest & \texttt{n\_estimators=100}, \texttt{max\_depth=10}, \texttt{random\_state=42}, \texttt{n\_jobs=-1} \\
XGBoost & \texttt{n\_estimators=300}, \texttt{max\_depth=6}, \texttt{learning\_rate=0.1}, \texttt{subsample=0.8}, \texttt{colsample\_bytree=0.8}, \texttt{random\_state=42}, \texttt{n\_jobs=-1}, \texttt{eval\_metric=logloss} \\

\hline
\end{tabularx}
\end{table}

\subsection{Feature-Reduction Experiment}
After internal model comparison, XGBoost was used for feature-reduction analysis because it achieved the strongest internal performance. First, XGBoost was trained using all 45 predictive CICIoMT2024 features. Built-in XGBoost feature importance was then used to rank features. Based on this ranking, three reduced feature sets were created: Top-20, Top-10, and Top-5. Separate XGBoost models were trained using each reduced feature set with the same hyperparameters as the full model.

The reduced models were evaluated on the same internal test records as the full model. Comparisons made after inspecting the baseline test results are exploratory. The ranked list of the 20 selected inputs is provided in Appendix~\ref{app:features}.

\subsection{SHAP-Based Feature-Level Explanation}
We used SHAP~\cite{Lundberg2017} to summarize feature contributions for the full and Top-20 models using 5,000 internal test records per model. We also explained 5,000 records from the test set of the separately fitted attack-family model. For feature $j$, the mean absolute attribution was

\begin{equation}
\text{MeanAbsSHAP}_{j} = \frac{1}{n}\sum_{i=1}^{n} |\phi_{ij}|,
\end{equation}
where $\phi_{ij}$ is the SHAP value of feature $j$ for sample $i$, and $n$ is the number of sampled test records.

To measure overlap between the two internal models' leading features, we computed

\begin{equation}
\text{TopKOverlap} = \frac{|S_{\text{full}}^{K} \cap S_{\text{top20}}^{K}|}{K},
\end{equation}
where $S_{\text{full}}^{K}$ and $S_{\text{top20}}^{K}$ represent the Top-$K$ SHAP feature sets from the full and Top-20 models, respectively. In this study, $K=10$.

\subsection{Behavior-Group Contribution Analysis}
To move beyond individual feature ranking, the CICIoMT2024 features were grouped into five network-flow behavior categories: timing/rate behavior, packet-size behavior, TCP flag/count behavior, protocol behavior, and statistical flow behavior.

\begin{itemize}\raggedright
    \item \textbf{Timing/rate group}: \texttt{Duration}, \texttt{Rate}, \texttt{Srate}, \texttt{Drate}, \texttt{IAT}. We retain the original grouping for reproducibility. The CICIoMT2024 field \texttt{Duration} refers to packet lifetime~\cite{DadkhahIoMT2024}\footnote{The dataset authors provide a \href{https://doi.org/10.20944/preprints202402.0898.v1}{feature dictionary in the preprint version} that distinguishes packet lifetime, individual packet length, and the sum of packet lengths.}, so this group also includes a packet-header attribute.
    \item \textbf{Packet-size behavior}: \texttt{Header\_Length}, \texttt{Tot sum}, \texttt{Min}, \texttt{Max}, \texttt{AVG}, \texttt{Std}, \texttt{Tot size};
    \item \textbf{TCP flag/count behavior}: \texttt{fin\_flag\_number}, \texttt{syn\_flag\_number}, \texttt{rst\_flag\_number}, \texttt{psh\_flag\_number}, \texttt{ack\_flag\_number}, \texttt{ece\_flag\_number}, \texttt{cwr\_flag\_number}, \texttt{ack\_count}, \texttt{syn\_count}, \texttt{fin\_count}, \texttt{rst\_count};
    \item \textbf{Protocol behavior}: \texttt{Protocol Type}, \texttt{HTTP}, \texttt{HTTPS}, \texttt{DNS}, \texttt{Telnet}, \texttt{SMTP}, \texttt{SSH}, \texttt{IRC}, \texttt{TCP}, \texttt{UDP}, \texttt{DHCP}, \texttt{ARP}, \texttt{ICMP}, \texttt{IGMP}, \texttt{IPv}, \texttt{LLC};
    \item \textbf{Statistical flow behavior}: \texttt{Number}, \texttt{Magnitue}, \texttt{Radius}, \texttt{Covariance}, \texttt{Variance}, \texttt{Weight}.
\end{itemize}

For each behavior group, group-level SHAP contribution was computed by summing the mean absolute SHAP values of features in that group:

\begin{equation}
G_m = \sum_{j \in \mathcal{F}_m} \text{MeanAbsSHAP}_{j},
\end{equation}
where $\mathcal{F}_m$ is the set of features belonging to behavior group $m$. The percentage contribution of each group was calculated as:

\begin{equation}
P_m = \frac{G_m}{\sum_{l=1}^{M}G_l} \times 100,
\end{equation}
where $M$ is the number of groups. Each model contributed only the features it used. These shares summarize the magnitude of individual attributions and depend on group size and feature dependence. They do not measure the effect of intervening on a group.

\subsection{Cross-Attack-Family Shift Evaluation}
The \texttt{attack\_family} field was derived from \texttt{attack\_type} for sampling and evaluation only. The \texttt{DDoS} and \texttt{DoS} labels were treated as mutually exclusive. Both families included TCP/IP and MQTT floods. We grouped labels containing \texttt{Recon} as reconnaissance, \texttt{ARP\_Spoofing} as ARP spoofing, and \texttt{MQTT-Malformed\_Data} as malformed MQTT. The model used the same 45 predictors as the internal model and output a binary attack decision.

Only benign, DoS, and DDoS records entered training and validation. The test set combined benign records and attacks from the three excluded families (Table~\ref{tab:shift_splits}). An attack counted as detected if the classifier assigned label 1, regardless of its family.

\begin{table}[H]
\centering
\caption{Cross-attack-family shift evaluation design.}
\label{tab:shift_splits}
\small\setlength{\tabcolsep}{4pt}\begin{tabular}{lrrrrl}
\hline
\textbf{Split} & \textbf{Samples} & \textbf{Benign} & \textbf{Attack} & \textbf{Columns} & \textbf{Attack Families} \\
\hline
Shift training & 300,000 & 150,000 & 150,000 & 49 & DDoS, DoS \\
Shift validation & 80,000 & 40,000 & 40,000 & 49 & DDoS, DoS \\
Shift testing & 62,334 & 31,167 & 31,167 & 49 & Recon, ARP, Malformed \\
\hline
\end{tabular}
\end{table}

The shift training set contained 109,266 DDoS samples, 40,734 DoS samples, and 150,000 benign samples. The shift validation set contained 29,035 DDoS samples, 10,965 DoS samples, and 40,000 benign samples. The shift test set contained 27,676 Recon samples, 1,744 ARP samples, 1,747 Malformed samples, and 31,167 benign samples. A new XGBoost model was trained on the shift training set using the same hyperparameters as the internal XGBoost model. In addition to aggregate metrics, family-wise recall was calculated for each unseen attack family. As the unseen attack subset was imbalanced across attack families, an additional family-balanced sensitivity test was created using equal samples from Recon, ARP, and Malformed attacks ($n=1{,}744$ per family) and a matching total number of benign samples ($n=5{,}232$). The same trained shift model was evaluated on this set without retraining.

We also computed macro recall from the original test counts, without subsampling. For family $f$ with $n_f$ attacks and recall $r_f$, pooled recall is $\sum_f n_f r_f/\sum_f n_f$, whereas macro recall is $(r_{\mathrm{Recon}}+r_{\mathrm{ARP}}+r_{\mathrm{Malformed}})/3$. Both summaries use exactly the same predictions.

\subsection{Exploratory Transfer to WUSTL-EHMS}
We trained a separate XGBoost model on ten CICIoMT2024 inputs and applied it to WUSTL-EHMS using the original experimental mapping in Table~\ref{tab:harmonized_feature_mapping}. The variable names in the first column are code aliases. Some pairs measure different quantities. In particular, CICIoMT2024 describes \texttt{Duration} as packet lifetime and \texttt{Tot size} as packet length, whereas the WUSTL fields represent flow duration and total bytes \cite{DadkhahIoMT2024,hady2020intrusion,BalharethIoMT2026}. Directional packet rates and loads also require unit and aggregation checks. The test therefore measures performance under this specific mapping. It cannot isolate the effect of a change in traffic distribution.

\begin{table}[H]
\centering
\caption{Approximate feature mapping used in the transfer experiment. Paired fields are not necessarily equivalent in meaning, units, or aggregation.}
\label{tab:harmonized_feature_mapping}
\small\setlength{\tabcolsep}{4pt}\begin{tabular}{lll}
\hline
\textbf{Code alias} & \textbf{CICIoMT2024 source} & \textbf{WUSTL-EHMS source} \\
\hline
\texttt{duration} & \texttt{Duration} & \texttt{Dur} \\
\texttt{rate} & \texttt{Rate} & \texttt{Rate} \\
\texttt{total\_bytes} & \texttt{Tot size} & \texttt{TotBytes} \\
\texttt{total\_packets} & \texttt{Number} & \texttt{TotPkts} \\
\texttt{avg\_packet\_size} & \texttt{AVG} & \texttt{TotBytes / TotPkts} \\
\texttt{max\_packet\_size} & \texttt{Max} & \texttt{max(sMaxPktSz, dMaxPktSz)} \\
\texttt{min\_packet\_size} & \texttt{Min} & \texttt{min(sMinPktSz, dMinPktSz)} \\
\texttt{inter\_packet\_time} & \texttt{IAT} & \texttt{mean(SIntPkt, DIntPkt)} \\
\texttt{src\_load} & \texttt{Srate} & \texttt{SrcLoad} \\
\texttt{dst\_load} & \texttt{Drate} & \texttt{DstLoad} \\
\hline
\end{tabular}
\end{table}

Dataset-specific identifiers, including source/destination addresses and MAC addresses, were excluded to reduce environment-specific leakage. Physiological variables in WUSTL-EHMS were also excluded because CICIoMT2024 does not contain equivalent patient-level attributes. Label-related columns and attack-category fields were excluded from all feature matrices.

We first evaluated the ten-input model on the balanced CICIoMT2024 test set. Without retraining, we scored all 16,318 WUSTL-EHMS records and a subset containing 2,046 records per class. The subset provides a sensitivity analysis of class prevalence. Separately, we fitted local models using a stratified 70/30 WUSTL-EHMS split (11,422 training and 4,896 test records). These local models used target labels for training, so they answer a different question from direct transfer.

Because WUSTL-EHMS was imbalanced, with 14,272 normal samples and 2,046 attack samples, an additional class-weighted XGBoost sensitivity analysis was conducted. The class weight was calculated as the ratio of normal to attack samples in the WUSTL training split using the \texttt{scale\_pos\_weight} parameter. This analysis assessed the precision--recall tradeoff under imbalance-aware training.

\subsection{Feature Correlations and In-Domain SHAP Rankings}
We computed pairwise Spearman correlations between the ten mapped inputs within each dataset to summarize monotonic relationships.

We compared feature rankings based on mean absolute SHAP values for two separately trained models, each evaluated on its own dataset. The WUSTL-EHMS analysis used all 4,896 local test records. We assigned average ranks to ties. Spearman's $\rho$ summarizes agreement across the ten feature ranks. The comparison combines differences in model fit, measurement, and evaluation samples.

\subsection{Evaluation Metrics}
Model performance was evaluated using accuracy, precision, recall, F1-score, ROC-AUC, and confusion matrices. Accuracy measured overall correctness, precision measured the reliability of predicted attack labels, recall measured the proportion of true attacks detected, and F1-score summarized the precision--recall balance. ROC-AUC measured threshold-independent discrimination using predicted probabilities. We report selected confusion counts to distinguish missed attacks from false alarms. The attack class was positive throughout.

\section{Results}
\label{sec:results}
\subsection{Internal CICIoMT2024 Baseline Performance}
Table~\ref{tab:baseline_results} shows the performance of Logistic Regression, Random Forest, and XGBoost on the balanced CICIoMT2024 internal test set. XGBoost achieved the strongest overall performance, with an accuracy of 0.9993, recall of 0.9988, F1-score of 0.9993, and ROC-AUC of 0.9999. Random Forest also performed strongly, producing no false positives, but it missed more attack samples than XGBoost. Logistic Regression provided a strong linear baseline but had the highest number of false negatives among the three models.

\begin{table}[H]
\centering
\caption{Internal CICIoMT2024 test performance of baseline models using all 45 features.}
\label{tab:baseline_results}
\small\setlength{\tabcolsep}{4pt}\begin{tabular}{lrrrrrr}
\hline
\textbf{Model} & \textbf{Accuracy} & \textbf{Precision} & \textbf{Recall} & \textbf{F1} & \textbf{ROC-AUC} & \textbf{FP/FN} \\
\hline
Logistic Regression & 0.9905 & 0.9964 & 0.9845 & 0.9904 & 0.9981 & 133 / 584 \\
Random Forest & 0.9981 & 1.0000 & 0.9962 & 0.9981 & 0.9999 & 0 / 142 \\
XGBoost & 0.9993 & 0.9999 & 0.9988 & 0.9993 & 0.9999 & 2 / 47 \\
\hline
\end{tabular}
\end{table}

\subsection{Feature-Reduction Results}
Table~\ref{tab:feature_reduction_results} compares models trained on the full set of 45 features and on the 20, 10, and 5 highest-ranked inputs. The F1-score fell from 0.9993 to 0.9992 with 20 features. The number of missed attacks increased at each reduction.

\begin{table}[H]
\centering
\caption{XGBoost feature-reduction performance on the internal CICIoMT2024 test set.}
\label{tab:feature_reduction_results}
\small\setlength{\tabcolsep}{4pt}\begin{tabular}{lrrrrrr}
\hline
\textbf{Feature Set} & \textbf{Features} & \textbf{Accuracy} & \textbf{Precision} & \textbf{Recall} & \textbf{F1} & \textbf{ROC-AUC} \\
\hline
All features & 45 & 0.9993 & 0.99995 & 0.9988 & 0.9993 & 0.9999 \\
Top-20 & 20 & 0.9992 & 0.99997 & 0.9985 & 0.9992 & 0.9999 \\
Top-10 & 10 & 0.9983 & 0.99981 & 0.9967 & 0.9983 & 0.9994 \\
Top-5 & 5 & 0.9924 & 0.99812 & 0.9866 & 0.9923 & 0.9990 \\
\hline
\end{tabular}
\end{table}

The confusion-matrix results followed the same pattern. The full model produced 2 false positives and 47 false negatives, while the Top-20 model produced 1 false positive and 58 false negatives. The Top-10 and Top-5 models produced 123 and 503 false negatives, respectively.

\subsection{Feature-Level SHAP Explanations}
SHAP analysis was used to identify the most influential features in the full XGBoost model and the Top-20 XGBoost model. Table~\ref{tab:shap_top_features} reports the Top-10 SHAP features for both models. In the full model, \texttt{IAT}, \texttt{Magnitue}, \texttt{rst\_count}, \texttt{Tot size}, and \texttt{AVG} were the five most influential features. In the Top-20 model, the leading features were \texttt{IAT}, \texttt{Magnitue}, \texttt{rst\_count}, \texttt{AVG}, and \texttt{Tot size}.

\begin{table}[H]
\centering
\caption{Top-10 SHAP features for the full XGBoost model and Top-20 XGBoost model.}
\label{tab:shap_top_features}
\begin{tabular}{rll}
\hline
\textbf{Rank} & \textbf{Full XGBoost} & \textbf{Top-20 XGBoost} \\
\hline
1 & \texttt{IAT} & \texttt{IAT} \\
2 & \texttt{Magnitue} & \texttt{Magnitue} \\
3 & \texttt{rst\_count} & \texttt{rst\_count} \\
4 & \texttt{Tot size} & \texttt{AVG} \\
5 & \texttt{AVG} & \texttt{Tot size} \\
6 & \texttt{Rate} & \texttt{Rate} \\
7 & \texttt{Max} & \texttt{Number} \\
8 & \texttt{Weight} & \texttt{Header\_Length} \\
9 & \texttt{Number} & \texttt{Weight} \\
10 & \texttt{syn\_count} & \texttt{UDP} \\
\hline
\end{tabular}
\end{table}

\begin{figure}[H]
    \centering
    \includegraphics[width=0.55\linewidth]{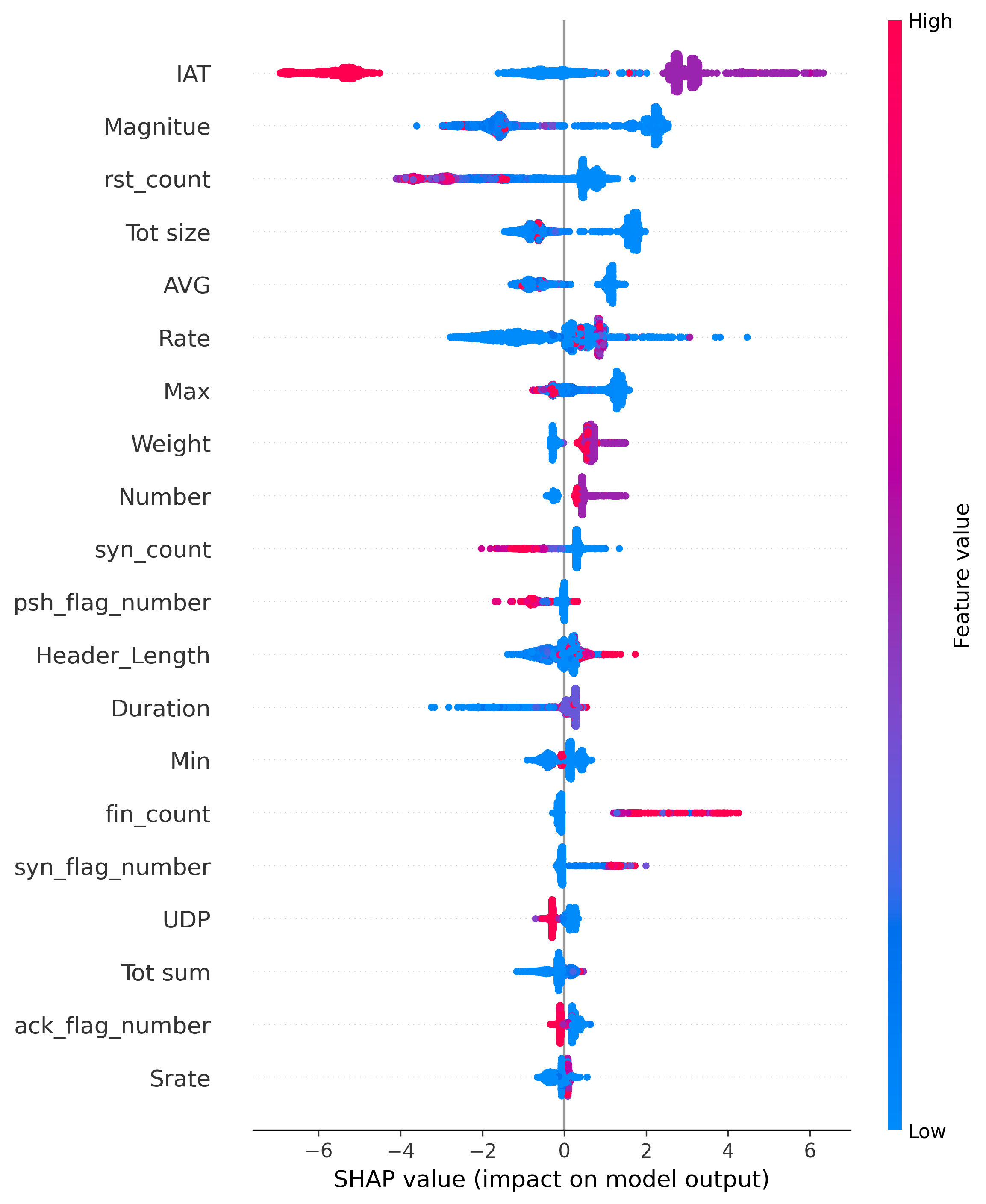}
    \caption{SHAP summary plot for the full 45-feature XGBoost model on a 5,000-sample CICIoMT2024 internal test subset. Features are ranked by mean absolute SHAP contribution. Each point represents one sample, with color indicating the original feature value. Positive SHAP values increase the model output toward the attack class, whereas negative SHAP values decrease the model output.}
    \label{fig:shap_summary_xgb_all45}
\end{figure}

As shown in Figure~\ref{fig:shap_summary_xgb_all45}, the SHAP summary plot confirms that \texttt{IAT}, \texttt{Magnitue}, \texttt{rst\_count}, \texttt{Tot size}, \texttt{AVG}, and \texttt{Rate} were among the most influential features in the full XGBoost model. Unlike the ranked feature table, the SHAP summary plot also shows the direction and spread of each feature's contribution across the sampled internal test records.

Eight of the full model's ten highest-ranked SHAP features were available to the Top-20 model. All eight also appeared in its ten leading SHAP features (overlap $=0.80$). The other two, \texttt{Max} and \texttt{syn\_count}, were excluded by the original XGBoost importance ranking.

\subsection{Behavior-Group Contribution Results}
Table~\ref{tab:behavior_group_results} shows the SHAP-based behavior-group contribution analysis. For the full XGBoost model, timing/rate behavior contributed the largest share of total SHAP importance at 29.21\%, followed by packet-size behavior at 24.88\%, statistical flow behavior at 21.56\%, TCP flag/count behavior at 18.04\%, and protocol behavior at 6.32\%.

The Top-20 model preserved a similar overall explanation structure. Timing/rate behavior remained the largest contributor at 30.32\%, while statistical flow behavior increased to 26.25\%. Protocol behavior remained the lowest contributor in both models.

\begin{table}[H]
\centering
\caption{SHAP behavior-group contribution for full and Top-20 XGBoost models.}
\label{tab:behavior_group_results}
\begin{tabular}{lrr}
\hline
\textbf{Behavior Group} & \textbf{Full XGBoost (\%)} & \textbf{Top-20 XGBoost (\%)} \\
\hline
Timing/rate behavior & 29.21 & 30.32 \\
Packet-size behavior & 24.88 & 19.96 \\
Statistical flow behavior & 21.56 & 26.25 \\
TCP flag/count behavior & 18.04 & 16.46 \\
Protocol behavior & 6.32 & 7.00 \\
\hline
\end{tabular}
\end{table}

\begin{figure}[H]
    \centering
    \includegraphics[width=0.95\linewidth]{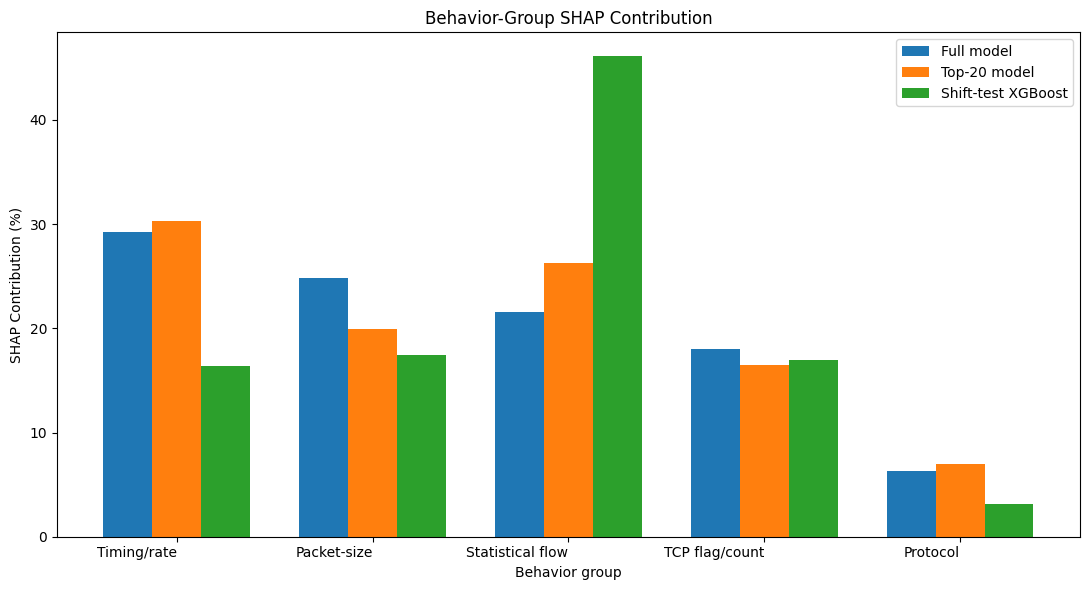}
    \caption{Shares of total absolute SHAP importance by feature group. The first two profiles describe internal models. The third describes a separately trained model evaluated on benign traffic and three held-out attack families.}
    \label{fig:behavior_group_contribution}
\end{figure}

Figure~\ref{fig:behavior_group_contribution} compares the two internal fits with the detector trained on benign, DoS, and DDoS traffic. The third profile differs in both training composition and evaluation sample.

\subsection{Cross-Attack-Family Shift Results}
Table~\ref{tab:shift_results} compares seen-family validation with unseen-family testing for the same detector. It missed one of 40,000 attacks in validation and 13,257 of 31,167 attacks in testing, with no false positives in either set.

\begin{table}[H]
\centering
\caption{Performance of the detector trained on benign, DDoS, and DoS records.}
\label{tab:shift_results}
\small
\begin{tabular}{lrrrr}
\toprule
Evaluation & Accuracy & Recall & F1 & ROC-AUC \\
\midrule
Seen-family validation & 0.99999 & 0.99998 & 0.99999 & 0.99999984 \\
Unseen-family test & 0.7873 & 0.5746 & 0.7299 & 0.9566 \\
\bottomrule
\end{tabular}

\end{table}

All 17,910 detected attacks came from the reconnaissance family (Table~\ref{tab:family_recall}). Pooled recall was $17{,}910/31{,}167=0.5746$. Giving each family equal weight on the same records yielded macro recall of $(17{,}910/27{,}676+0+0)/3=0.2157$.

\begin{table}[H]
\centering
\caption{Family-wise recall on unseen attack families.}
\label{tab:family_recall}
\begin{tabular}{lrrr}
\hline
\textbf{Attack Family} & \textbf{Correctly Detected} & \textbf{Total Attacks} & \textbf{Recall} \\
\hline
Recon & 17,910 & 27,676 & 0.6471 \\
ARP & 0 & 1,744 & 0.0000 \\
Malformed & 0 & 1,747 & 0.0000 \\
\hline
\end{tabular}
\end{table}

On the family-balanced subset, the detector identified 1,132 of 1,744 reconnaissance records (recall 0.6491) and no ARP spoofing or malformed MQTT records. The resulting pooled recall of 0.2164 was close to the full test set's macro recall (Table~\ref{tab:family_balanced_shift}).

\begin{table}[H]
\centering
\caption{Sensitivity analysis using a family-balanced unseen attack-family shift test.}
\label{tab:family_balanced_shift}
\small
\setlength{\tabcolsep}{4pt}
\begin{tabular}{lrrrrr}
\hline
\textbf{Evaluation} & \textbf{Acc.} & \textbf{Prec.} & \textbf{Rec.} & \textbf{F1} & \textbf{AUC} \\
\hline
Family-balanced unseen shift & 0.6082 & 1.0000 & 0.2164 & 0.3558 & 0.8510 \\
\hline
\end{tabular}
\end{table}

Statistical flow features accounted for the largest share of absolute SHAP importance in the separately trained detector evaluated on the shift test sample (46.10\%, Table~\ref{tab:shift_behavior_group}).

\begin{table}[H]
\centering
\caption{Behavior-group SHAP contribution under cross-attack-family shift.}
\label{tab:shift_behavior_group}
\begin{tabular}{lr}
\hline
\textbf{Behavior Group} & \textbf{Contribution (\%)} \\
\hline
Statistical flow behavior & 46.10 \\
Packet-size behavior & 17.43 \\
TCP flag/count behavior & 16.91 \\
Timing/rate behavior & 16.41 \\
Protocol behavior & 3.14 \\
\hline
\end{tabular}
\end{table}

\subsection{Exploratory Transfer and Local WUSTL-EHMS Evaluation}
The ten-input source model achieved an internal F1-score of 0.9987 (Table~\ref{tab:external_results}). Applied directly to WUSTL-EHMS, it flagged 14,271 of 14,272 normal records (99.993\% false positive rate) and 2,042 of 2,046 attacks. In the balanced subset it flagged every normal record. The higher F1-score on that subset reflects the larger share of attacks among the evaluated records.

In-domain WUSTL-EHMS training achieved 0.9299 accuracy, 0.6332 F1-score, and 0.8541 ROC-AUC. A class-weighted WUSTL model improved recall from 0.4821 to 0.6759, but precision and F1-score decreased.

\begin{table}[H]
\centering
\caption{Ten-input source model evaluated internally and on WUSTL-EHMS, followed by locally trained models evaluated on a separate 30\% holdout.}
\label{tab:external_results}
\small\setlength{\tabcolsep}{4pt}\begin{tabular}{lrrrrr}
\hline
\textbf{Experiment} & \textbf{Accuracy} & \textbf{Precision} & \textbf{Recall} & \textbf{F1} & \textbf{ROC-AUC} \\
\hline
CICIoMT mapped internal test & 0.9987 & 0.9998 & 0.9976 & 0.9987 & 0.9999 \\
CICIoMT $\rightarrow$ WUSTL original & 0.1252 & 0.1252 & 0.9980 & 0.2225 & 0.6882 \\
CICIoMT $\rightarrow$ WUSTL balanced & 0.4990 & 0.4995 & 0.9980 & 0.6658 & 0.6887 \\
WUSTL in-domain unweighted & 0.9299 & 0.9221 & 0.4821 & 0.6332 & 0.8541 \\
WUSTL in-domain weighted & 0.8150 & 0.3699 & 0.6759 & 0.4781 & 0.8547 \\
\hline
\end{tabular}
\end{table}

\subsection{Cross-Dataset Correlations and In-Domain Explanations}
Spearman correlation analysis showed that both datasets contained highly correlated mapped features, but their correlation structures differed. In CICIoMT2024, the strongest correlations included \texttt{rate} and \texttt{src\_load} ($\rho=1.0000$), \texttt{avg\_packet\_size} and \texttt{max\_packet\_size} ($\rho=0.9813$), and \texttt{total\_bytes} and \texttt{avg\_packet\_size} ($\rho=0.9710$). In WUSTL-EHMS, the strongest correlations included \texttt{rate} and \texttt{dst\_load} ($\rho=0.999998$), \texttt{total\_bytes} and \texttt{total\_packets} ($\rho=0.999997$), and \texttt{duration} and \texttt{rate} ($\rho=-0.999815$).

\begin{figure}[H]
    \centering
    \includegraphics[width=\linewidth]{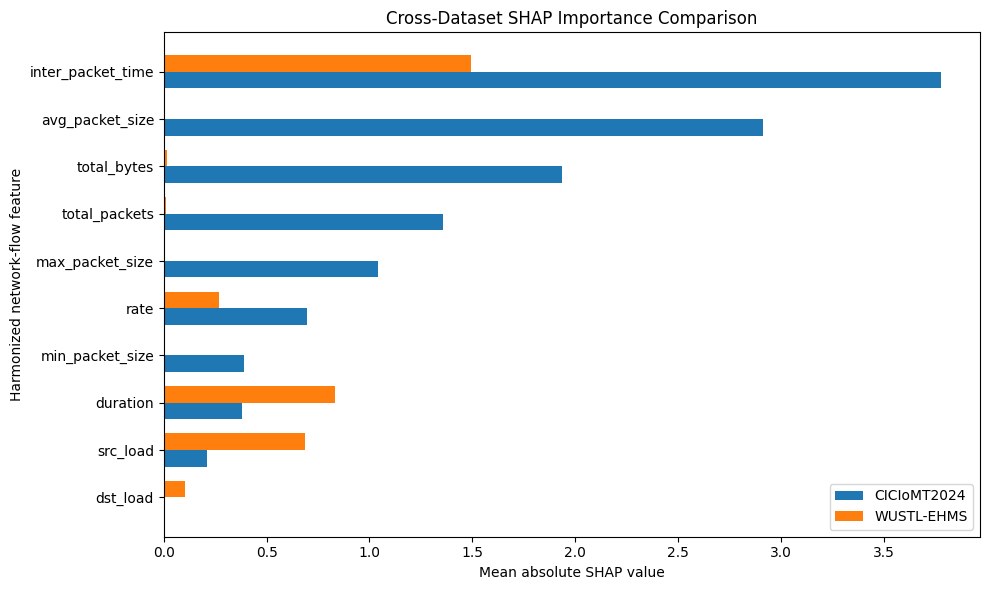}
    \caption{Mean absolute SHAP values from separate in-domain models using the ten mapped inputs. Each model was explained on its own dataset. This comparison does not track the transferred model across datasets.}
    \label{fig:cross_dataset_shap_comparison}
\end{figure}

Figure~\ref{fig:cross_dataset_shap_comparison} shows the attribution profiles for the two in-domain models.

The two models both ranked \texttt{inter\_packet\_time} first. The CICIoMT2024 model ranked average packet size second, whereas the WUSTL-EHMS model ranked duration second. The observed rank correlation was $\rho=-0.1033$ across ten inputs (nominal $p=0.7763$).

Table~\ref{tab:wustl_shap_group} reports the WUSTL-EHMS in-domain behavior-group SHAP contribution. Timing/rate behavior dominated WUSTL predictions, accounting for 75.99\% of total SHAP importance, followed by load behavior at 23.14\%. Packet-size/volume behavior contributed less than 1\%.

\begin{table}[htbp]
\centering
\caption{WUSTL-EHMS in-domain behavior-group SHAP contribution using mapped inputs.}
\label{tab:wustl_shap_group}
\begin{tabular}{lr}
\hline
\textbf{Behavior Group} & \textbf{Contribution (\%)} \\
\hline
Timing/rate behavior & 75.99 \\
Load behavior & 23.14 \\
Packet-size/volume behavior & 0.86 \\
\hline
\end{tabular}
\end{table}

\section{Discussion}
\label{sec:discussion}

\subsection{What the internal comparison establishes}
Logistic regression achieved an F1-score of 0.9904, indicating that even a linear boundary separated much of the sampled traffic. Random Forest produced zero false alarms and missed 142 attacks. XGBoost missed 47 attacks at the cost of two false alarms. Its higher recall and F1-score motivated the subsequent analyses. The relative operational costs of those errors would depend on attack prevalence and the capacity to investigate alerts.

\subsection{Feature reduction and attribution}
Reducing the input count from 45 to 20 changed the F1-score by approximately 0.0001, yet the detector missed 11 additional attacks. The number of missed attacks rose to 503 with five features. These counts make the cost of feature reduction visible even when rounded scores appear similar. We did not measure extraction time, memory use, or inference latency.

The overlap of 0.80 was the largest possible given the selected inputs. All eight eligible features remained among the leading ten, but overlap ignores changes in order, magnitude, and the direction of contributions to individual predictions.

\subsection{Behavior-Group Contributions and Network-Flow Interpretation}
The timing/rate group accounted for the largest share of absolute SHAP importance in both internal models (Table~\ref{tab:behavior_group_results}). Its composition changed considerably. The full model had five inputs in this group, while the Top-20 model retained only \texttt{IAT} and \texttt{Rate} (Appendix~\ref{app:features}). Together, these two inputs accounted for 30.32\% of the reduced model's total absolute attribution. A similar group share can therefore conceal a narrower set of measurements.

The relative importance of packet-size and statistical-flow features also changed. In the full model, packet-size features ranked second. In the reduced model, statistical-flow features took their place. This reversal is less apparent from the eight shared features in the two Top-10 lists (Table~\ref{tab:shap_top_features}). Group shares depend on how many inputs each group contains and how correlated inputs share attribution. They describe the fitted models and cannot establish which traffic characteristics caused an attack.

\subsection{Why the attack mix matters}
Reconnaissance accounted for 27,676 of 31,167 unseen attacks and every true positive. Consequently, the pooled recall of 57.46\% largely reflected detection of that family. When each family received equal weight, recall fell to 21.57\% without changing a single prediction. Balanced subsampling yielded a similar estimate. Neither summary alone conveys that all 3,491 ARP spoofing and malformed MQTT records were missed.

The binary detector had learned from denial-of-service traffic. Its uneven recall is consistent with limited transfer of the patterns learned from that traffic. This experiment cannot identify which features caused the missed detections.

\subsection{Interpreting the SHAP profiles}
Statistical-flow features accounted for 21.56\% of absolute SHAP importance in the full internal model and 46.10\% in the held-out-family experiment. Both the training distribution and the records being explained changed between these experiments. The difference therefore describes two model--sample combinations. Isolating the effect of the evaluation population would require explaining the same fitted model on comparable seen- and unseen-family samples with a common explanation procedure.

\subsection{Transfer across measurement systems}
The transferred model correctly classified only one benign WUSTL-EHMS record. Its high attack recall would therefore provide little practical reassurance. Under this mapping, the detector raised an alarm for almost every record. Rebalancing the test population increased precision and F1 without improving its ability to recognize normal traffic.

The datasets differ in attack composition and in how they measure traffic. For example, the packet length used here as a proxy for total bytes differs from a flow total. Alajaji used \texttt{Tot sum} for this mapping \cite{AlajajiShift2026}. Changing the input would require refitting and reevaluating the source model. A stronger transfer study would extract measurements with consistent definitions, units, directions, and aggregation windows from each source.

The local WUSTL-EHMS models achieved ROC-AUC values near 0.85. Class weighting increased recall while increasing false alarms from 25 to 707. The local fits show that the selected inputs contain predictive information within WUSTL-EHMS. They cannot establish why the transferred detector failed. Likewise, differences in feature correlations and the low observed SHAP rank correlation are descriptive. With ten dependent inputs and two fitted models, the large nominal $p$-value does not establish explanation instability.

\subsection{Implications for IoMT and IoT Security Research}
Reporting the number of detected and missed attacks for each family lets readers estimate recall for a different traffic mix. For example, if reconnaissance accounted for half of the unseen attacks and the other two families made up the remainder, the recalls in Table~\ref{tab:family_recall} would imply a pooled recall of approximately 32.36\%. This calculation assumes that recall within each family stays constant. It illustrates the sensitivity of a benchmark score to the attack mix without requiring a new model fit.

The same reporting principle applies to false alarms. In the WUSTL-EHMS experiment, the higher F1-score on the balanced subset could suggest an improvement, even though the detector flagged every benign record in that subset. Reporting false alarms per benign record alongside F1 makes this distinction visible. For cross-testbed studies, documenting each input's units, direction, and aggregation window would also help researchers identify which measurements can be reproduced at a new site.

\subsection{Limitations}
The internal splits preserved the published training and test partitions, but row-level sampling does not establish independence across devices or captures. The balanced test sets do not represent a measured deployment prevalence. The attack-family experiment used one training-family combination, and its seen-family comparator was a validation set. Differences between the original partitions may also affect that comparison. The family-balanced subset reuses test records and provides a sensitivity analysis. We did not quantify variation over repeated training runs, SHAP samples, or independent captures. Cross-dataset conclusions apply only to the mapping evaluated here.

\section{Conclusion}
\label{sec:conclusion}
The clearest limitation of this IoMT detector emerged when results were separated by attack family. High internal scores and substantial overlap in leading features coexisted with complete misses on two held-out families. Reporting both pooled and family-wise recall makes that failure visible. Cross-dataset tests should also report false alarms and verify the meaning of each transferred measurement before attributing errors to changes in network traffic.

\section*{Data Availability Statement}
The original datasets are available from the \href{https://www.unb.ca/cic/datasets/iomt-dataset-2024.html}{Canadian Institute for Cybersecurity} and \href{https://www.cse.wustl.edu/~jain/ehms/}{Washington University in St. Louis}. The author will make processed results and analysis code available on reasonable request or through a public repository upon publication.

\appendix
\section{Inputs selected by XGBoost}
\label{app:features}
In descending order of built-in feature importance, the selected inputs were
\texttt{Magnitue}, \texttt{AVG}, \texttt{fin\_count}, \texttt{rst\_flag\_number}, \texttt{Tot size},
\texttt{Number}, \texttt{Weight}, \texttt{ARP}, \texttt{HTTPS}, \texttt{IPv},
\texttt{syn\_flag\_number}, \texttt{rst\_count}, \texttt{IAT}, \texttt{LLC}, \texttt{TCP},
\texttt{HTTP}, \texttt{Variance}, \texttt{Header\_Length}, \texttt{UDP}, and \texttt{Rate}.
The five- and ten-input models used the first five and ten entries, respectively.

\bibliographystyle{IEEEtran}
\bibliography{references}

\end{document}